\documentclass[USenglish]{lipics-v2021}
\usepackage{graphicx}
\hypersetup{
    colorlinks=true,
    linkcolor=blue
    }

\nolinenumbers

\newcommand{\ddF}{d_{\mathrm{dF}}}
\newcommand{\Trans}{\operatorname{Trans}^{*}}
\newcommand{\Oh}{\widetilde O}

\def\eps{{\varepsilon}}

\authorrunning{M. Katz}
\Copyright{Matthew J. Katz}


\author{Matthew J. Katz}
    {The Stein Faculty of Computer and Information Science, Ben-Gurion University of the Negev, Beer Sheva, Israel}
    {matya@bgu.ac.il}
    {http://orcid.org/0000-0002-0672-729X}
    {Partially supported by Israel Science Foundation Grant 495/23.}


\title{A Simple Bootstrap for Constant-Factor Approximation of the Discrete Fr\'echet Distance}

\titlerunning{A Simple Bootstrap for Discrete Fr\'echet Approximation}

\begin{document}

\maketitle

\begin{abstract}
We give a simple deterministic hierarchy of constant-factor approximation algorithms for the discrete Fr\'echet distance between two polygonal curves with $n$ vertices each in fixed dimension $d$. For every fixed integer $r\ge1$ and every $\eps>0$, the hierarchy yields a $(2^{r+1}-1+\eps)$-approximation in time
\[
  \Oh_{d,r,\eps}\!\left(n^{3/2+1/(4r+2)}\right).
\]
In particular, we obtain a $(7+\eps)$-approximation in $\Oh_{d,\eps}(n^{8/5})$ time. More generally, for any fixed $\gamma>0$, we obtain a constant-factor approximation in $\Oh(n^{3/2+\gamma})$ time, with an approximation factor of $2^{O(1/\gamma)}$.

The main ingredient of our approach is a simple bootstrap for approximate reachability queries in the discrete free-space matrix. Suppose that two curves with at most $m$ vertices each can be preprocessed independently in $\Oh(m^2)$ time per curve, so that reachability queries can be answered in $\Oh(m^p)$ time with approximation factor $c$. We show how to improve the query time to $\Oh(m^{2-1/p})$ at the expense of increasing the approximation factor to $2c+1$, while maintaining the same preprocessing bound. Starting with the standard quadratic-time exact procedure, we apply this transformation repeatedly. Only then do we partition the original $n$-vertex curves into blocks and apply the resulting reachability procedure to each pair of blocks.
\end{abstract}

\section{Introduction}\label{sec:intro}

The Fr\'echet distance and its discrete variant are fundamental
similarity measures for polygonal curves.
For two curves $P$ and $Q$ with $n$ and $m$ vertices, respectively,
the discrete Fr\'echet distance can be computed by the classical
dynamic program in $O(nm)$ time~\cite{EiterMannila94}.  For balanced inputs, Agarwal, Ben Avraham, Kaplan, and Sharir obtained the first mildly subquadratic algorithm for the discrete Fr\'echet distance~\cite{AgarwalBenAvrahamKaplanSharir14}, and most recently Chan and Hair obtained a deterministic $O((n^2/\log^2 n)\log^2\log n)$-time algorithm~\cite{ChanHair26}.  Bringmann showed that a strongly subquadratic exact algorithm for the discrete Fr\'echet distance would imply an exponential improvement over exhaustive search for unrestricted CNF-SAT~\cite{Bringmann14}. Thus, even in light of recent progress on fixed-width SAT, his reduction continues to provide evidence that a substantially subquadratic exact algorithm may be difficult to obtain.

This hardness evidence has motivated a recent sequence of constant-factor approximation algorithms.  Cheng, Huang, and Zhang obtained the first strongly subquadratic constant-factor approximation~\cite{ChengHuangZhang25}.  Liu and Wang subsequently gave a randomized $(5+\eps)$-approximation for the discrete distance in $\Oh_{d,\eps}(nm^{4/5})$ time~\cite{LiuWang26}, while van der Horst and Ophelders obtained a deterministic $(3+\eps)$-approximation in $\Oh(n^{5/3})$ time for balanced inputs~\cite{vanDerHorstOphelders26}.  See also Bringmann and Mulzer~\cite{BringmannMulzer16} and Chan and Rahmati~\cite{ChanRahmati18} for earlier approximation tradeoffs, and Blank~\cite{Blank26} for the imbalanced setting.

In this paper we give a simple deterministic hierarchy for balanced inputs.  The main idea is to improve a reachability procedure for pairs of curves of size at most $m$ several times before decomposing the original $n$-vertex input curves into blocks.  At every improvement step, the preprocessing of each $m$-vertex curve remains quadratic, while the query exponent decreases according to
$p\longmapsto 2-\frac1p$
and the approximation factor changes according to $c\mapsto2c+1$.  Starting from exact quadratic dynamic programming, the query exponents become
$2,\frac32,\frac43,\frac54,\ldots,$
while the approximation factors become $1,3,7,15,\ldots$.  Only after these improvements do we partition the original curves into blocks and apply the resulting reachability procedure to the block pairs.  This yields an explicit factor-versus-running-time tradeoff approaching a running-time exponent of $3/2$ from above.

Throughout, the ambient dimension $d$ is fixed.  By \emph{balanced} inputs we mean that the two curves have the same order of magnitude; for simplicity, all theorem statements assume that each curve has $n$ vertices.  The notation $\Oh(\cdot)$ hides polylogarithmic factors in the input size, with subscripts indicating dependence on fixed parameters.

\subsection{Our results}\label{sec:results}

For every fixed integer $r\ge1$, we obtain
\begin{equation}\label{eq:main-family-intro}
  \text{a }(2^{r+1}-1+\eps)\text{-approximation in time }
  \Oh_{d,r,\eps}\!\left(n^{(3r+2)/(2r+1)}\right) .
\end{equation}
The first few instances are
\[
\begin{array}{c|c}
\text{approximation factor} & \text{running-time exponent}\\ \hline
3+\eps & 5/3\\
7+\eps & 8/5\\
15+\eps & 11/7\\
31+\eps & 14/9.
\end{array}
\]
Since
$\frac{3r+2}{2r+1}=\frac32+\frac{1}{4r+2},$
for every fixed $\gamma>0$, choosing
$r= \max\left\{1,\left\lceil\frac{1}{4\gamma}\right\rceil\right\}$
gives a deterministic $(2^{r+1}-1+\eps)$-approximation in
$\Oh_{d,r,\eps}(n^{3/2+\gamma})$
time.  Thus the approximation factor needed for exponent $3/2+\gamma$ is $2^{O(1/\gamma)}$.

A particularly attractive tradeoff is obtained for $r=2$: a $(7+\eps)$-approximation in time $\Oh_{d,\eps}(n^{8/5})$.

\subsection{The main idea}\label{sec:overview}

\begin{figure}[t]
  \centering
  \includegraphics[width=0.9\linewidth]{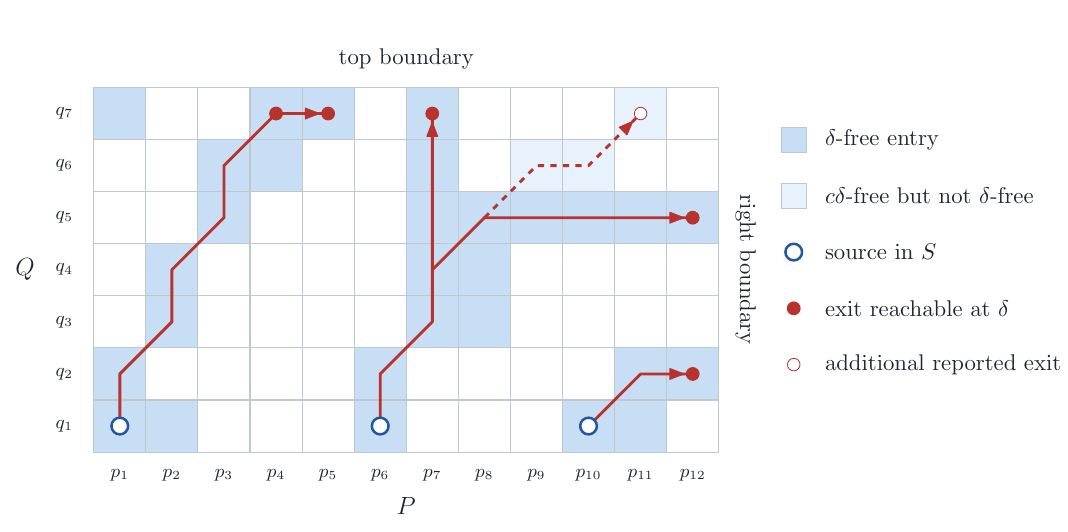}
  \caption{An approximate source-relative reachability query.
The solid paths witness reachability at threshold $\delta$,
while the dashed path leads to an additional exit at threshold $c\delta$.}
  \label{fig:reachability}
\end{figure}

We first describe the construction for a fixed distance threshold $\delta>0$. Consider two curves $P=(p_1,\ldots,p_a)$ and $Q=(q_1,\ldots,q_b)$, each with at most $m$ vertices. Their discrete free-space matrix at threshold $\delta$ is the $a\times b$ matrix whose entry $(i,j)$ is called $\delta$-free if $\|p_i-q_j\|\le\delta$. Thus, a monotone path through $\delta$-free entries, using the moves $(1,0)$, $(0,1)$, and $(1,1)$, corresponds to a discrete matching in which every matched pair is at distance at most $\delta$. A reachability query specifies an arbitrary set of source entries on the bottom boundary of this matrix and asks which entries on the top and right boundaries can be reached from these sources by monotone paths through $\delta$-free entries (see Figure~\ref{fig:reachability}). An approximate query must report every exit that is reachable at threshold $\delta$, while every reported exit must be reachable at the larger threshold $c\delta$, where $c$ is the approximation factor.

Suppose that each of the two curves can be preprocessed independently in $\Oh(m^2)$ time, before the other curve and the source set are known, so that the reachability queries just described can subsequently be answered in $\Oh(m^p)$ time with approximation factor $c$. 
We show how to answer the same reachability queries using $\Oh(m^2)$ preprocessing per curve and $\Oh(m^{2-1/p})$ query time, with approximation factor $2c+1$.

To obtain the $(2-1/p,2c+1)$ reachability procedure, choose a smaller scale $s<m$. During preprocessing, divide each of the two curves into a fixed sequence of subcurves, each containing at most $s$ vertices, such that consecutive subcurves share exactly one endpoint. Preprocess each such subcurve so that the assumed $(p,c)$ reachability procedure can be applied to pairs of these $s$-vertex subcurves.

During a query, designate one curve as the \emph{host} $T$, drawn horizontally from left to right in the free-space matrix, and the other as the \emph{query curve} $Q$, drawn vertically from bottom to top. We refer to the preprocessed subcurves of size at most $s$ of $T$ as \emph{host tiles}, and to the preprocessed subcurves of size at most $s$ of $Q$ as \emph{query pieces} $Z_1,Z_2,\ldots$. The query pieces are processed in order, from bottom to top.

For each query piece $Z_t$, the current source set $S_t$ consists of the host indices from which $Z_t$ can be entered after the preceding query pieces have been processed. We first seek a contiguous host subcurve whose discrete Fr\'echet distance from $Z_t$ is at most $c\delta$; we call such a subcurve a \emph{surrogate} for $Z_t$. The key idea is that the surrogate search ignores the current source set and instead uses as \emph{geometric starts} all host indices at or above a lower bound specified below whose entry with the first vertex of $Z_t$ is $\delta$-free.

\begin{figure}[t]
  \centering
  \includegraphics[width=0.78\linewidth]{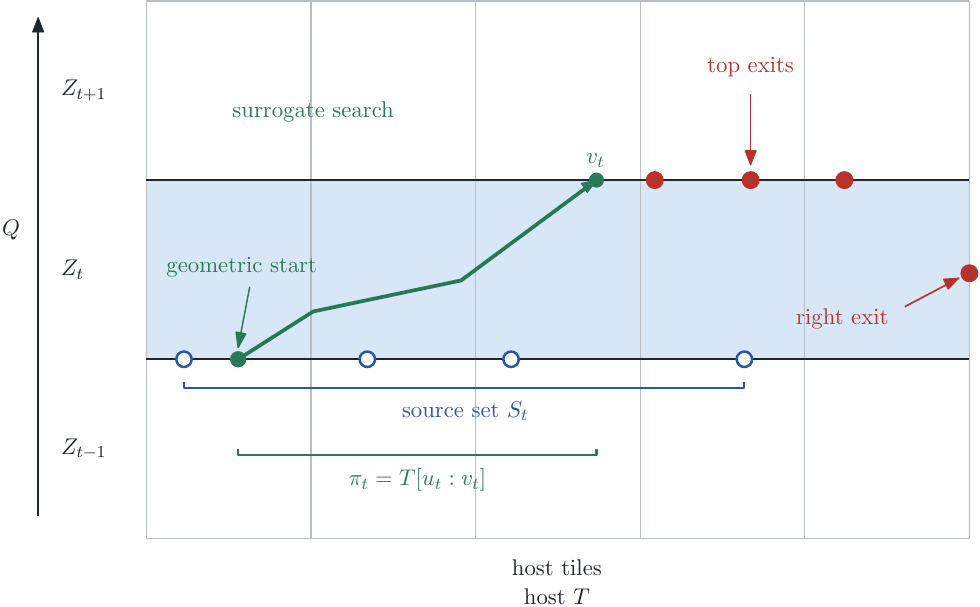}
  \caption{The three tasks performed for a query piece $Z_t$.}
  \label{fig:bootstrap}
\end{figure}

For each query piece $Z_t$, we perform three tasks (see Figure~\ref{fig:bootstrap}):
\begin{enumerate}[(1)]
\item \emph{Find a surrogate.} Temporarily ignore the current source set and scan the host tiles from left to right, using the assumed $(p,c)$ reachability procedure to propagate paths from geometric starts and across tile boundaries. We stop when the scan first reaches the top boundary of the submatrix corresponding to $Z_t$. Here $T[x:y]=(t_x,\ldots,t_y)$ denotes the subcurve of $T$ from its $x$-th vertex to its $y$-th vertex. The resulting path determines a contiguous host subcurve
$\pi_t=T[u_t:v_t]$
whose discrete Fr\'echet distance from $Z_t$ is at most $c\delta$. The surrogate may span several host tiles, and its endpoints $u_t$ and $v_t$ need not coincide with tile boundaries.
\item \emph{Compute the top-boundary exits.} If a surrogate is found, we use an exact transfer structure of Liu and Wang~\cite{LiuWang26} to compute a set of top-boundary exits guaranteed to contain all those reachable from the current sources at threshold $\delta$. These exits become the sources for the next query piece. If no surrogate is found, no exact path from the original source set traverses all of $Z_t$, and hence there is no exact top-boundary exit to preserve.
\item \emph{Compute the right-boundary exits.} Independently of whether a surrogate is found, we compute the right-boundary exits of the current submatrix from the current source set. For this purpose, we use the longest suffix of $T$ that admits a $\delta$-simplification with at most $s$ vertices (a $\delta$-simplification of a curve is a curve whose discrete Fr\'echet distance from it is at most $\delta$). During preprocessing, we find this suffix, compute a minimum-size $\delta$-simplification of it, and preprocess the simplification for the assumed $(p,c)$ reachability procedure at threshold $2\delta$. We map the current sources lying on this suffix to the corresponding vertices of the simplification and perform one query on the simplification and $Z_t$ at threshold $2\delta$. The right-boundary exits reported by this query are reported as exits of the overall reachability query.
\end{enumerate}

The crucial property of the surrogate is what we call \emph{domination}. Let $\pi_t=T[u_t:v_t]$ be the surrogate found for $Z_t$. Consider any path at threshold $\delta$ from the original source set that reaches the top boundary of the submatrix corresponding to $Z_t$, and let $y$ be the host index where it reaches that boundary. The host index at which this path enters the submatrix is included among the geometric starts of the surrogate search. By completeness of the assumed reachability procedure, the scan must find a top-boundary exit no later than $y$: it stops at the first host tile for which a top-boundary exit is reported and chooses the smallest such exit in that tile. Thus $v_t\le y$, and we may use $v_t$ as the lower bound for the surrogate search for the next query piece.

There are $O(m/s)$ query pieces. By domination, the surrogate scans move monotonically from left to right and make only $O(m/s)$ recursive calls altogether. Including the one recursive call used for right-boundary exits per query piece, the total number of recursive calls remains $O(m/s)$. These calls therefore cost
$\Oh(ms^{p-1}).$
The $O(m/s)$ exact transfers and the construction of the source sets for the right-boundary queries cost an additional
$\Oh(m^2/s).$
Choosing $s=\Theta(m^{1/p})$ balances the two terms and gives query time
$\Oh(m^{2-1/p}).$

The approximation factor becomes $2c+1$. For top-boundary exits, an exact continuation is within distance $\delta$ of $Z_t$, while the surrogate is within distance $c\delta$ of $Z_t$. Thus exact transfer through the surrogate at radius $(c+1)\delta$ preserves every exact continuation. Conversely, any host subcurve returned by this transfer is within distance $(c+1)\delta+c\delta=(2c+1)\delta$ of $Z_t$. For right-boundary exits, querying the simplification at threshold $2\delta$ ensures completeness, while mapping the reported paths back to the host adds at most $\delta$ to the threshold $2c\delta$.

The two structures of Liu and Wang require only $\Oh(m^2)$ preprocessing time per curve. In addition, preprocessing the $O(m/s)$ subcurves of size at most $s$ and the simplification used in item 3 for the assumed $(p,c)$-reachability procedure takes a total of $\Oh(ms)$ time. Thus, the preprocessing bound remains $\Oh(m^2)$ per curve, and we obtain the transformation
\begin{equation}\label{eq:local-bootstrap-intro}
  (p,c)\longmapsto\left(2-\frac1p,\,2c+1\right).
\end{equation}
Starting from the exact quadratic procedure $(p,c)=(2,1)$, repeated applications give
\[
  (2,1)\longrightarrow(3/2,3)\longrightarrow(4/3,7)\longrightarrow(5/4,15)\longrightarrow\cdots.
\]

After applying the local transformation $r$ times, we partition each original $n$-vertex curve into blocks of $B$ vertices. There are $O(n/B)$ blocks per curve. We use the resulting reachability procedure to propagate reachability through the resulting grid of block pairs. Since each block requires $\Oh(B^2)$ preprocessing, the total preprocessing cost is
$\Oh(nB).$
If $p_r$ denotes the query exponent after $r$ local bootstrap steps, then there are $O((n/B)^2)$ pairs of blocks, and processing each pair takes $\Oh(B^{p_r})$ time. Hence the total query cost is
$\Oh\!\left(\frac{n^2}{B^{2-p_r}}\right).$
Balancing this with the preprocessing cost gives the running-time exponent stated above.

\subsection{Recent concurrent work}\label{sec:relation-hwz}

While this work was nearing completion, we learned of the recent preprint of Huang, Wang, and Zhang~\cite{HuangWangZhang26}.  They give a deterministic constant-factor approximation in $O((m+n)^{1+\eps})$ time for both the continuous and discrete Fr\'echet distance.  Our work was developed independently.  Their result is asymptotically stronger, and their framework alternates improvements to a single-curve data structure with improvements to the query procedure.  In contrast, our discrete-specific construction keeps the single-curve preprocessing quadratic, repeatedly applies the reachability-query improvement described above, and performs one block decomposition of the original input at the end.  This gives a direct route to the $3/2+\gamma$ running-time exponent and the explicit factor-versus-time tradeoff of Section~\ref{sec:results}.

\subsection{Organization}\label{sec:organization}

Section~\ref{sec:interface} formalizes the reachability problem. Section~\ref{sec:local-bootstrap} describes and analyzes a single bootstrap step, and Section~\ref{sec:iteration} shows how to apply it repeatedly. Section~\ref{sec:globalization} uses the resulting reachability procedure to obtain an approximate decision algorithm for the original curves. Finally, Section~\ref{sec:value} shows how to obtain an approximation of the discrete Fr\'echet distance.

\section{Source-relative reachability and preprocessing}\label{sec:interface}

Let $A=(a_1,\ldots,a_k)$ and $B=(b_1,\ldots,b_\ell)$ be two curves, and let $\ddF(A,B)$ denote their discrete Fr\'echet distance.  For a threshold $\delta>0$, the $(i,j)$ entry of their $k\times \ell$ discrete free-space matrix is \emph{$\delta$-free} if $\|a_i-b_j\|\le\delta$.  A monotone path through $\delta$-free entries, using the moves $(1,0)$, $(0,1)$, and $(1,1)$, corresponds to a discrete matching in which every matched pair is at distance at most $\delta$.

Let $S$ be a set of entries on the bottom boundary of the free-space matrix of $A$ and $B$, which we call the \emph{source set}.  We allow $S$ to contain entries that are not $\delta$-free; such entries cannot start an exact path and may simply be discarded.  An \emph{exit} is an entry on the top or right boundary.  We write
$E_\delta(A,B;S)$
for the set of exits reachable from $S$ by monotone paths through $\delta$-free entries.  We call this problem \emph{source-relative reachability} because the source set $S$ is part of the query rather than being fixed to the lower-left corner.

An approximate reachability procedure is required to satisfy two guarantees: completeness and soundness.  It is \emph{complete at threshold $\delta$} if every exit in $E_\delta(A,B;S)$ is reported.  It is \emph{$c$-sound} if every reported exit is reachable from some source in $S$ by a monotone path through $c\delta$-free entries.  We attach to every reported exit one such witnessing source.  Thus, if $\widehat E$ denotes the set of reported exits,
$E_\delta(A,B;S)\subseteq\widehat E\subseteq E_{c\delta}(A,B;S).$
The source labels will allow us to compose approximate reachability across adjacent free-space submatrices without increasing the approximation factor.

\begin{definition}\label{def:achievable-pair}
Let $1\le p\le2$ and $c\ge1$. We say that $(p,c)$ is \emph{achievable with quadratic preprocessing} if, for every $m$ and threshold $\delta$, each curve with at most $m$ vertices can be preprocessed independently in deterministic $\Oh(m^2)$ time so that the following holds.  Given two such preprocessed curves $A$ and $B$, together with a source set $S$ on the bottom boundary of their free-space matrix, the source-relative reachability query can be answered in deterministic $\Oh(m^p)$ time.  Let $\widehat E$ denote the set of exits reported by the query.  Then
$E_\delta(A,B;S)\subseteq\widehat E\subseteq E_{c\delta}(A,B;S).$
Each reported exit stores a source in $S$ witnessing its reachability at threshold $c\delta$.
\end{definition}

Exact multi-source dynamic programming shows that $(2,1)$ is achievable with quadratic preprocessing.  Indeed, the standard quadratic dynamic program works unchanged with an arbitrary source set on the bottom boundary: all $\delta$-free sources are initialized as reachable, and one witnessing source label can be propagated with each reachable entry.  No preprocessing is needed for correctness; we may simply charge $O(m^2)$ preprocessing for uniformity.

We will use two elementary observations repeatedly.  First, suppose two reachability paths meet at the same free-space entry.  If one path uses only $\alpha$-free entries and the other only $\beta$-free entries, then their concatenation uses only $\max\{\alpha,\beta\}$-free entries.  Thus approximation factors do not add when reachability paths are concatenated.

Second, by transposing a free-space matrix we mean exchanging the roles of the two curves, so that entry $(i,j)$ becomes $(j,i)$.  In particular, the left boundary becomes the bottom boundary.  Thus the same reachability procedure can be used for sources entering from the left, since the two curves are preprocessed independently.

\section{The local bootstrap}\label{sec:local-bootstrap}

Assume that $(p,c)$ is achievable with quadratic preprocessing.  We show that
$\left(2-\frac1p,\,2c+1\right)$
is also achievable with quadratic preprocessing.

Let $T=(t_1,\ldots,t_M)$ and $Q$ be two curves, each with at most $m$ vertices, and fix a threshold $\delta>0$.  We write $T[x:y]=(t_x,\ldots,t_y)$ for a contiguous subcurve of $T$.  We assume $m\ge2$, since for $m=1$ the free-space matrix consists of a single cell.  Let $s$ be an integer with $2\le s\le m$.  We keep $s$ as a free parameter and choose it later in the running-time analysis.

\subsection{Setup}\label{sec:local-prepared-objects}

During preprocessing, partition each curve into $O(m/s+1)$ consecutive subcurves, which we call \emph{tiles}.  Each tile has at most $s$ vertices.  Consecutive tiles share exactly one endpoint; whenever such a shared endpoint must be associated with a unique tile, we use the tile that begins at that endpoint.  Preprocess every tile independently for the assumed $(p,c)$ procedure at thresholds $\delta$ and $2\delta$.

At query time, draw $T$ horizontally and $Q$ vertically in the free-space matrix.  Let
$Z_1,Z_2,\ldots,Z_k, \qquad k=O(m/s+1),$
be the tiles of $Q$, now viewed as \emph{query pieces} and processed from bottom to top.  Let $S_t$ denote the source set on the bottom boundary of the free-space submatrix for $T$ and $Z_t$.  Since every source lies on this bottom boundary, we represent it simply by its host index.  Initially, $S_1=S$, the source set of the original reachability query.  After $Z_t$ has been fully traversed, the reached host indices on the top boundary become the sources for $Z_{t+1}$, since consecutive query pieces share one endpoint.

For the surrogate search, we maintain a second state variable.  Let $L_t$ be the smallest host index from which the surrogate search for $Z_t$ is allowed to start, with $L_1=1$.  Before processing $Z_t$, we discard from $S_t$ every source whose corresponding bottom-boundary entry is not $\delta$-free.  Such sources may have been produced by the approximate processing of the preceding query piece, but none can be reached by a path at threshold $\delta$.

At the beginning of the processing of $Z_t$, we maintain two invariants:
\begin{enumerate}
\item Every host index at which an exact path from the original source set $S$ can enter $Z_t$ belongs to $S_t$ and is at least $L_t$.
\item Every source in $S_t$ carries the label of an original source in $S$ from which it is reachable at threshold $(2c+1)\delta$.
\end{enumerate}
We refer to these as the completeness and soundness invariants, respectively.  Both invariants hold initially, since $L_1=1$ and every retained source in $S_1$ is $\delta$-free and carries its own label.

Each query piece is processed in three stages.  First, we ignore the source set $S_t$ and search for a host subcurve that is geometrically close to $Z_t$, which we use as the surrogate.  Second, if the surrogate search succeeds, we use the surrogate to compute the top-boundary exits corresponding to $S_t$.  Finally, regardless of whether the surrogate search succeeds, we compute the right-boundary exits corresponding to $S_t$.  If the surrogate search fails, we stop after the third stage without processing the remaining query pieces.

\subsection{Surrogate search}\label{sec:surrogate-main}

The surrogate search deliberately ignores the source set $S_t$.  Instead, it allows as \emph{geometric starts} the $\delta$-free bottom-boundary entries whose host indices are at least $L_t$.  These entries are not necessarily reachable from the initial source set $S_1=S$; they are used only to locate a host subcurve that is geometrically close to $Z_t$.

Begin at the host tile containing $L_t$; if $L_t$ is a shared tile endpoint, use the tile that begins at $L_t$.  Then scan the host tiles from left to right.

Let $U$ be the current host tile and consider the free-space matrix for $U$ and $Z_t$.  The surrogate search may enter this matrix through its bottom boundary and, except for the first scanned host tile, also through its left boundary.

We first handle the bottom boundary.  In the first host tile, the sources for the child query, that is, the invocation of the assumed $(p,c)$ reachability procedure on $U$ and $Z_t$, are all $\delta$-free bottom-boundary entries whose host indices are at least $L_t$; in each subsequent host tile, all $\delta$-free bottom-boundary entries are used.  We run the child $(p,c)$ reachability procedure on $U$ and $Z_t$ with these entries as sources.  The child procedure reports top- and right-boundary exits: it reports every such exit that is reachable at threshold $\delta$, and every exit it reports is reachable from one of the chosen sources at threshold $c\delta$.

If $U$ is not the first scanned host tile, there may also be paths entering through its left boundary.  The possible left-boundary entries are exactly the right-boundary exits propagated from the preceding host tile.  We transpose the local free-space matrix, so that these entries become bottom-boundary sources, and run the same child procedure a second time.  We then map its reported exits back to the original orientation and combine them with the exits from the first call.

Every reported right-boundary exit is propagated to the following host tile.  If either child call reports a top-boundary exit, then the entire query piece $Z_t$ has been traversed and the surrogate search succeeds.

Each geometric start is labeled by its host index.  Whenever a boundary exit is propagated to a subsequent host tile, it retains the label of the geometric start from which it was reached.  By child soundness and concatenation across tile boundaries, every reported boundary exit is reachable from the geometric start whose label it carries at threshold $c\delta$.  Thus, when a top-boundary exit is eventually found, its label identifies the starting host index of the corresponding path at threshold $c\delta$.

Stop at the first host tile that produces a top-boundary exit.  Among all such exits in this tile, choose the one with smallest host index, and call this index $v_t$.  Let $u_t$ be the label carried by this exit, that is, the host index of the geometric start from which it was reached.  We define
$\pi_t=T[u_t:v_t].$
The subcurve $\pi_t$ is the surrogate for $Z_t$.  It may begin and end inside host tiles and may span several tiles.  By child soundness and concatenation across tile boundaries,
\begin{equation}\label{eq:surrogate-quality}
  \ddF(\pi_t,Z_t)\le c\delta.
\end{equation}
The starting index $u_t$ is not necessarily in $S_t$; reachability from $S_t$ will be handled only after the surrogate has been found.

\begin{figure}[t]
  \centering
  \includegraphics[width=0.85\linewidth]{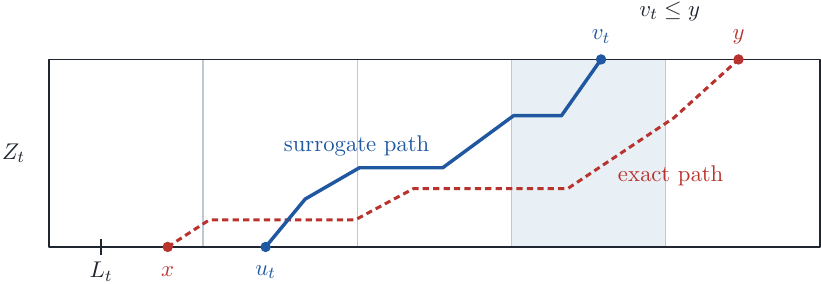}
  \caption{The domination property. The shaded tile is the host tile
at which the surrogate search terminates. Any exact traversal
starting at an index $x\ge L_t$ ends at an index $y\ge v_t$.}
  \label{fig:domination}
\end{figure}

The key property of the surrogate is that its ending host index is not larger than that of any traversal of $Z_t$ at threshold $\delta$ that starts at or after $L_t$ (see Figure~\ref{fig:domination}).

\begin{lemma}[Surrogate domination]\label{lem:fixed-tile-domination}
Suppose $x\ge L_t$ and
$\ddF(T[x:y],Z_t)\le\delta.$
Then the surrogate search succeeds and returns $\pi_t=T[u_t:v_t]$ with
$u_t\ge L_t, \qquad v_t\le y.$
If the surrogate search fails, no such traversal exists.
\end{lemma}

\begin{proof}
Consider a discrete matching between $T[x:y]$ and $Z_t$ at threshold $\delta$, with $x\ge L_t$.  Since $x$ is an allowed geometric start, child completeness guarantees that the surrogate search can follow the boundary entries of this matching from one host tile to the next.  Hence, unless the search terminates earlier, it reaches the top boundary in the host tile containing $y$, where $y$ is reported as a top-boundary exit.

The surrogate search stops at the first host tile that produces a top-boundary exit.  Therefore it either stops in an earlier tile, or in the tile containing $y$.  In the latter case it chooses the smallest top-boundary exit in that tile.  In either case $v_t\le y$.  Moreover, $u_t\ge L_t$, since every allowed geometric start has host index at least $L_t$.

If the surrogate search fails, no such traversal can exist, since completeness would otherwise force the search to reach the top boundary.
\end{proof}

\subsection{Monotonicity of the surrogate scans}\label{sec:tile-amortization}

After finding the surrogate $\pi_t=T[u_t:v_t]$, set
$L_{t+1}=v_t.$
This is safe by domination: every traversal of $Z_t$ at threshold $\delta$ that starts at or after $L_t$ ends at a host index $y\ge v_t$.  Hence an exact continuation into the next query piece cannot require the surrogate search to start before $v_t$.

The lower bound $L_{t+1}$ applies only to the surrogate search.  The source set $S_{t+1}$ may still contain approximate sources with host indices smaller than $v_t$.

Let $i_t$ be the index of the first host tile inspected by the surrogate search for $Z_t$, and, if the search succeeds, let $j_t$ be the index of the first host tile that produces a top-boundary exit.  If the surrogate search for $Z_{t+1}$ is performed, then, since $L_{t+1}=v_t$, it begins in the tile containing $v_t$, using the tile that begins at $v_t$ if $v_t$ is a shared tile endpoint.  This tile has index $j_t$ or larger.  Hence
$i_{t+1}\ge j_t.$

Thus the surrogate scans never move backward.  Over all query pieces, the total number of advances from one host tile to the next is at most the total number of host tiles, $O(m/s+1)$.  In addition, we count the last tile inspected by each surrogate search, whether successful or not.  Since there are $O(m/s+1)$ query pieces, this contributes another $O(m/s+1)$ tiles in total.  If a surrogate search fails, it is the last one performed.  Hence, over all query pieces, the surrogate searches process only
\begin{equation}\label{eq:tile-count}
  O(m/s+1)
\end{equation}
host tiles in total.

\subsection{Restoring reachability from the source set}\label{sec:top-transfer-main}

We now return to the source set $S_t$.  To compute the top-boundary exits corresponding to $S_t$, we use an exact transfer structure of Liu and Wang~\cite[Lemma~5.5 and Theorem~5.6]{LiuWang26}.  For a host curve $T$, an auxiliary curve $C$, a radius $R>0$, a set $S$ of host indices, and a contiguous subcurve $\pi$ of $C$, define
\[
 \Trans_C(\pi,R,S)=
 \{j:\text{ for some } i\in S,\ i\le j\text{ and }\ddF(T[i:j],\pi)\le R\}.
\]
Thus $\Trans_C(\pi,R,S)$ is the set of host indices that can be reached from $S$ while matching $\pi$ within distance $R$.

For a curve $C$, we denote by $|C|$ the number of its vertices.

\begin{lemma}[Exact auxiliary transfer, Liu--Wang]\label{lem:labeled-transfer}
Let $T$ be a host curve with $N$ vertices, $C$ an auxiliary curve, and $R$ a fixed radius.  After deterministic $\Oh(N|C|)$-time preprocessing of $T$ and $C$, given any contiguous subcurve $\pi$ of $C$ and any set $S$ of host indices, one can compute $\Trans_C(\pi,R,S)$ in $\Oh(N)$ time.  For each returned index $j$, one can also report an index $i\in S$ witnessing its membership in $\Trans_C(\pi,R,S)$, without affecting the asymptotic bounds.
\end{lemma}

Although not explicitly stated by Liu and Wang, it is straightforward to augment their data structure to report a witnessing source for each returned index without increasing the asymptotic running time.

In our application, the auxiliary curve is the host curve itself, i.e., $C=T$.  We therefore construct the transfer structure for $(T,T)$ at radius $(c+1)\delta$ in $\Oh(m^2)$ time.  Each transfer query then takes $\Oh(m)$ time.

Suppose the surrogate search for $Z_t$ returns $\pi_t$.  Consider a path at threshold $\delta$ from the original source set $S$ that enters the free-space submatrix corresponding to $Z_t$ at host index $x$ and reaches its top boundary at host index $y$.  By the completeness invariant, $x\in S_t$ and $x\ge L_t$.  Since $\ddF(T[x:y],Z_t)\le\delta$ and $\ddF(\pi_t,Z_t)\le c\delta$ (by~\eqref{eq:surrogate-quality}), we deduce from the triangle inequality that
\[
  \ddF(T[x:y],\pi_t)\le(c+1)\delta.
\]
Thus, the transfer query $\Trans_T(\pi_t,(c+1)\delta,S_t)$ returns every exactly reachable top-boundary exit.

Conversely, suppose the transfer query returns a host index $y$ with a witnessing index $x\in S_t$.  Then
\[
\begin{aligned}
  \ddF(T[x:y],Z_t)
  &\le \ddF(T[x:y],\pi_t)+\ddF(\pi_t,Z_t)\\
  &\le(c+1)\delta+c\delta\\
  &=(2c+1)\delta.
\end{aligned}
\]
We attach to $y$ the original source label carried by $x$.  By the soundness invariant, the path from this original source to $x$ is at threshold $(2c+1)\delta$.  By concatenating it with the path from $x$ to $y$, we obtain a path at threshold $(2c+1)\delta$ from the original source to $y$.

If $t<k$, let the host indices returned by the transfer query form $S_{t+1}$.  By the completeness of the transfer procedure and the domination property, every host index at which an exact path from the original source set can enter $Z_{t+1}$ belongs to $S_{t+1}$ and is at least $L_{t+1}$.  Thus, the completeness invariant is preserved.  The soundness argument above establishes that the soundness invariant is preserved as well.  Discarding sources whose corresponding bottom-boundary entries are not $\delta$-free does not affect either invariant.  Note that $S_{t+1}$ may also contain indices smaller than $L_{t+1}$.

If the surrogate search fails, no path at threshold $\delta$ from the original source set can traverse all of $Z_t$.  Thus, after computing the right-boundary exits corresponding to $Z_t$, we stop without processing the remaining query pieces.

\subsection{Right-boundary exits}\label{sec:right-main}

It remains to compute the right-boundary exits of the free-space submatrix corresponding to $T$ and $Z_t$.  These exits correspond to paths that reach the final host vertex $t_M$ after traversing a prefix of $Z_t$.  Recall that these exits must be computed regardless of whether the surrogate search succeeds.

To compute these exits using a child query on curves with at most $s$ vertices each, we use a second structure of Liu and Wang~\cite[Lemmas~3.5, 3.7, and~3.8]{LiuWang26}.

A $\delta$-simplification of a curve $A$ is a curve $C$ such that $\ddF(A,C)\le\delta$.  The vertices of $C$ are not necessarily vertices of $A$.  Let
$k^*_{\rm d}(A,\delta)=\min\{|C|:\ddF(A,C)\le\delta\}$
denote the minimum number of vertices in a $\delta$-simplification of $A$.

A $\delta$-block of $A$ is a contiguous subcurve whose vertices can be enclosed in a ball of radius $\delta$.  The greedy partition of $A$ into $\delta$-blocks is obtained by repeatedly choosing the longest prefix of the remaining curve that is a $\delta$-block.  For each block, we choose the center of an enclosing ball of radius $\delta$ as its representative.

Liu and Wang show that the curve formed by the representatives of the blocks of the greedy partition is a minimum-size $\delta$-simplification of $A$.  We use the following result.

\begin{lemma}[Minimum-size simplification, Liu--Wang]\label{lem:simplification-interface}
Given an $N$-vertex curve $T$ and a threshold $\delta$, one can preprocess $T$ in deterministic $\Oh_d(N^2)$ time such that, for any subcurve $T[i:j]$,
\begin{itemize}
\item $k^*_{\rm d}(T[i:j],\delta)$ can be obtained in $O(1)$ time.
\item A minimum-size $\delta$-simplification $\zeta_{i,j}$, together with the corresponding greedy partition of $T[i:j]$, can be reported in $O(|\zeta_{i,j}|)$ time.
\end{itemize}
Moreover, for any vertex $t_x$ of $T[i:j]$, the discrete Fr\'echet distance between $T[x:j]$ and the suffix of $\zeta_{i,j}$ starting at the representative of the block containing $t_x$ is at most $\delta$.
\end{lemma}

The last property follows directly from the construction of the simplification.

During preprocessing, we apply the preceding lemma to the host curve $T$ at threshold $\delta$.  Let $H=T[\ell:M]$ be the longest suffix of $T$ that admits a $\delta$-simplification with at most $s$ vertices, and let $\zeta$ be its minimum-size simplification obtained from the greedy partition.  By the preceding lemma, we can determine $\ell$ by binary search in $O(\log M)$ time and compute $\zeta$ and its corresponding greedy partition in $O(s)$ time.  Since $\zeta$ depends only on $T$, $s$, and $\delta$, we can preprocess it for the child procedure at threshold $2\delta$ during the preprocessing of $T$.  This takes $\Oh(s^2)$ time.

Consider an exact path from the original source set that enters the free-space submatrix corresponding to $T$ and $Z_t$ at host index $x$ and reaches its right boundary after traversing a prefix $Z'$ of $Z_t$.  By the completeness invariant, $x\in S_t$.  Moreover,
$\ddF(T[x:M],Z')\le\delta.$
Since $|Z'|\le s$, the curve $Z'$ is itself a $\delta$-simplification of $T[x:M]$ with at most $s$ vertices.  By the choice of $H$ as the longest suffix admitting such a simplification, we have $x\ge\ell$.  Thus, to ensure completeness when computing the right-boundary exits, it suffices to consider the sources in $S_t$ whose host indices belong to $H$.

\begin{figure}[t]
  \centering
  \includegraphics[width=0.78\linewidth]{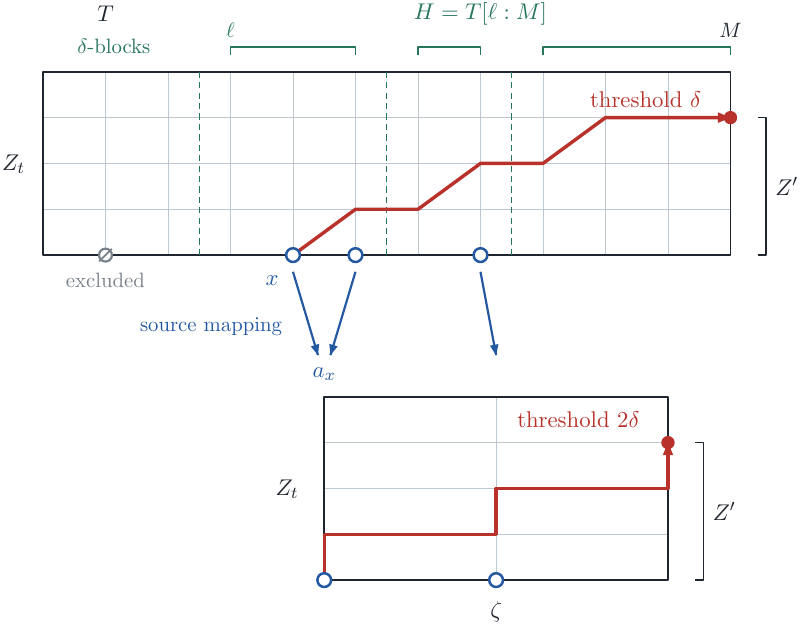}
  \caption{Computing right-boundary exits using a minimum-size
$\delta$-simplification of the host suffix $H=T[\ell:M]$.
The blue arrows indicate the mapping of sources to block
representatives. The red paths illustrate how a traversal
at threshold $\delta$ induces a traversal at threshold $2\delta$.}
  \label{fig:simplification}
\end{figure}

For each source $x\in S_t$ with $x\ge\ell$, let $a_x$ be the representative of the block containing $t_x$ in the greedy partition of $H$.  Recall that before processing $Z_t$, we discard from $S_t$ all sources whose corresponding bottom-boundary entries are not $\delta$-free.  Thus, both $a_x$ and the first vertex of $Z_t$ are within distance $\delta$ of $t_x$, and hence are within distance $2\delta$ of each other.  The entry corresponding to this pair of vertices on the bottom boundary of the free-space matrix for $\zeta$ and $Z_t$ is therefore $2\delta$-free.  We use all such entries as the source set for the child query.  If several sources in $S_t$ are mapped to the same bottom-boundary entry of this matrix, we retain an arbitrary one of them together with its original source label.  We then apply the child procedure to $\zeta$ and $Z_t$ at threshold $2\delta$ and retain the reported right-boundary exits (see Figure~\ref{fig:simplification}).

We now establish completeness.  Consider an exact path from the original source set that reaches the right boundary of the current free-space submatrix after entering it at host index $x$ and traversing a prefix $Z'$ of $Z_t$.  Let $\zeta'$ be the suffix of $\zeta$ starting at the representative of the block containing $t_x$.  By the suffix property of the simplification,
$\ddF(T[x:M],\zeta')\le\delta.$
Since $\ddF(T[x:M],Z')\le\delta$, we deduce from the triangle inequality that
$\ddF(\zeta',Z')\le 2\delta.$
By child completeness, the corresponding right-boundary exit is reported.

Conversely, suppose the child procedure reports a right-boundary exit corresponding to a prefix $Z'$ of $Z_t$.  Let $x\in S_t$ be the host index retained for the source from which the child procedure reached this exit.  By construction, $x\ge\ell$.  Let $\zeta'$ be the suffix of $\zeta$ starting at the representative of the block containing $t_x$.  By child soundness,
$\ddF(\zeta',Z')\le 2c\delta.$
Since $\ddF(T[x:M],\zeta')\le\delta$, we deduce from the triangle inequality that
$\ddF(T[x:M],Z')\le(2c+1)\delta.$
We attach to the reported exit the original source label carried by $x$.  By the soundness invariant, the path from this original source to $x$ is at threshold $(2c+1)\delta$.  By concatenating it with the path corresponding to the matching of $T[x:M]$ and $Z'$, we obtain a path at threshold $(2c+1)\delta$ from the original source to the reported exit.

The output of the reachability procedure consists of the right-boundary exits reported for all processed query pieces and the top-boundary exits reported for the last query piece $Z_k$, if the transfer query for $Z_k$ is performed.  By the preceding arguments, the procedure is complete at threshold $\delta$ and sound at threshold $(2c+1)\delta$.

\subsection{Query time and preprocessing}\label{sec:local-runtime}

As shown in Section~\ref{sec:tile-amortization}, the total number of host tiles processed by the surrogate searches over all query pieces is $O(m/s+1)$, and each such tile requires at most two child queries. The additional work per inspected tile is $O(s)$ and is dominated by the cost of the child queries.  In addition, computing the right-boundary exits requires one child query per query piece.  Since there are $O(m/s+1)$ query pieces, the total time spent on child queries is
$\Oh\!\left(\left(\frac{m}{s}+1\right)s^p\right)=\Oh(ms^{p-1}+s^p).$
For each query piece, the transfer query, if performed, takes $\Oh(m)$ time, while constructing the source set for the child query that computes the right-boundary exits takes $O(m)$ time.  The total time spent on these operations is therefore
$\Oh\!\left(\left(\frac{m}{s}+1\right)m\right)=\Oh(m^2/s+m).$
Hence, the total query time is
\begin{equation}\label{eq:local-query-cost}
  \Oh\!\left(ms^{p-1}+\frac{m^2}{s}+s^p+m\right).
\end{equation}
Setting $s=m^{1/p}$ (rounded to an integer between $2$ and $m$) balances the first two terms.  Since $s\le m$, the remaining two terms are dominated by the first two.  Thus, the query time is
$\Oh(m^{2-1/p}).$

The preprocessing time remains quadratic, up to polylogarithmic factors.  Constructing the two structures of Liu and Wang takes $\Oh(m^2)$ time.  In addition, we preprocess each of the $O(m/s+1)$ tiles for the child procedure at thresholds $\delta$ and $2\delta$, and the simplification $\zeta$ at threshold $2\delta$.  Since each of these curves has at most $s$ vertices, preprocessing each of them takes $\Oh(s^2)$ time.  Thus, the total preprocessing time is
\[
  \Oh\!\left(m^2+\left(\frac{m}{s}+1\right)s^2\right)
  =\Oh(m^2+ms+s^2)=\Oh(m^2).
\]

We have thus established the following theorem.

\begin{theorem}[Source-relative bootstrap]\label{thm:preprocessed-bootstrap}
If $(p,c)$ is achievable with quadratic preprocessing, then so is
$\left(2-\frac1p,\,2c+1\right).$
\end{theorem}

\section{Iterating the local bootstrap}\label{sec:iteration}

Let $p_0=2$ and $c_0=1$, and, for $r\ge0$, define
\[
  p_{r+1}=2-\frac1{p_r},\qquad c_{r+1}=2c_r+1.
\]
Since $(2,1)$ is achievable with quadratic preprocessing, Theorem~\ref{thm:preprocessed-bootstrap} implies inductively that every pair $(p_r,c_r)$ is achievable.  Solving the two recurrences gives
\begin{equation}\label{eq:local-closed-forms}
  p_r=\frac{r+2}{r+1}=1+\frac1{r+1},\qquad c_r=2^{r+1}-1.
\end{equation}
Thus, the first few pairs are
$(2,1),\quad (3/2,3),\quad (4/3,7),\quad (5/4,15),\quad\ldots.$
The first coordinate is the query-time exponent, and the second is the approximation factor.

Recall that a single bootstrap step invokes the child procedure at thresholds $\delta$ and $2\delta$.  Thus, at each successive level of the construction, the threshold either remains unchanged or doubles.  After $r$ bootstrap steps, all thresholds used belong to the set
$\{\delta,2\delta,4\delta,\ldots,2^r\delta\}.$
The radii required for the transfer structures also belong to this set.  Indeed, after $r-j$ levels of recursion, the current threshold is $2^q\delta$ for some $q\le r-j$.  If $j\ge1$, the corresponding transfer radius is
\[
  (c_{j-1}+1)2^q\delta=2^{j+q}\delta\le2^r\delta.
\]
Since $r$ is fixed, preprocessing for all the required thresholds and radii does not affect the asymptotic preprocessing bound of $\Oh(m^2)$, by induction using the preprocessing analysis of Section~\ref{sec:local-runtime}.

\begin{corollary}[Local hierarchy]\label{cor:local-hierarchy}
For every fixed integer $r\ge0$, after $\Oh_{d,r}(m^2)$-time preprocessing of each curve, source-relative reachability queries on two curves with at most $m$ vertices each can be answered in
$\Oh_{d,r}\!\left(m^{1+1/(r+1)}\right)$
time.  The procedure is complete at threshold $\delta$ and sound at threshold $(2^{r+1}-1)\delta$.
\end{corollary}

\section{Applying the local procedure to the original curves}\label{sec:globalization}

We now apply the local reachability procedure obtained after $r$ bootstrap steps to the original input curves $P$ and $Q$, each having $n$ vertices.  Let $B$ be a parameter to be chosen later.  Partition each curve into $O(n/B+1)$ consecutive blocks of at most $B$ vertices, with consecutive blocks sharing one endpoint.  Preprocess each block independently according to Corollary~\ref{cor:local-hierarchy}.

The pairs of blocks form a grid of submatrices of the full free-space matrix.  We process these submatrices in a topological order, so that the submatrices immediately below and immediately to the left of the current submatrix, if they exist, have already been processed.

Each submatrix receives a set of sources on its bottom boundary and a set of sources on its left boundary.  For the bottom-boundary sources, we apply the local reachability procedure directly.  For the left-boundary sources, we transpose the submatrix, apply the same procedure, and map the reported exits back to the original orientation.  We take the union of the reported exits and pass them to the corresponding neighboring submatrices.

Completeness follows by considering an exact path from the lower-left entry of the full free-space matrix and restricting it to each submatrix that it traverses.  The path enters each such submatrix through its bottom or left boundary, and the completeness of the local procedure guarantees that the corresponding exit is reported.

For soundness, every source of the current submatrix is reachable from the lower-left entry of the full free-space matrix at threshold $c_r\delta$.  Every reported exit is reachable from one of these sources at the same threshold.  By concatenating the two paths, we obtain a path from the lower-left entry to the reported exit at threshold $c_r\delta$.  Thus, the approximation factor does not increase as we move from one submatrix to the next.

To solve the discrete Fr\'echet decision problem, we initialize the process with the lower-left entry of the full free-space matrix as the only source, provided it is $\delta$-free; otherwise we answer NO.  After processing all submatrices, we answer YES if and only if the upper-right entry has been reported.  By completeness, if $\ddF(P,Q)\le\delta$, the answer is YES.  By soundness, a YES answer implies that
$\ddF(P,Q)\le c_r\delta.$

There are $O(n/B)$ blocks per curve, each of which can be preprocessed in $\Oh_{d,r}(B^2)$ time.  Thus, the total preprocessing time is
$\Oh_{d,r}\!\left(\frac{n}{B}B^2\right)=\Oh_{d,r}(nB).$
The number of submatrices is $O((n/B)^2)$.  By Corollary~\ref{cor:local-hierarchy}, each submatrix can be processed in $\Oh_{d,r}(B^{p_r})$ time, where $p_r=1+1/(r+1)$.  Hence, the total time spent processing the submatrices is
$\Oh_{d,r}\!\left(\frac{n^2}{B^{2-p_r}}\right).$

Balancing the preprocessing time and the time spent processing the submatrices gives $B^{3-p_r}=n$.  We therefore choose
$B=n^{1/(3-p_r)}=n^{(r+1)/(2r+1)}$
(rounded to an integer).  The resulting running time for a fixed threshold $\delta$ is
\begin{equation}\label{eq:global-exponent}
  \Oh_{d,r}\!\left(n^{(3r+2)/(2r+1)}\right)
  =\Oh_{d,r}\!\left(n^{3/2+1/(4r+2)}\right).
\end{equation}

We use the following standard terminology for the resulting decision guarantee.

\begin{definition}[$c$-gap decision]\label{def:gap-decision}
A $c$-gap decision procedure at threshold $\delta$ must answer YES if the true distance is at most $\delta$, must answer NO if the true distance is greater than $c\delta$, and may answer either way if the true distance lies in $(\delta,c\delta]$.
\end{definition}

\begin{theorem}[Fixed-threshold hierarchy]\label{thm:fixed-threshold}
For every fixed integer $r\ge0$, there is a deterministic $(2^{r+1}-1)$-gap decision algorithm for the discrete Fr\'echet distance between two $n$-vertex curves that runs in
$\Oh_{d,r}\!\left(n^{(3r+2)/(2r+1)}\right)$
time.
\end{theorem}

\section{From gap decision to an approximate distance}\label{sec:value}

Let $c_r=2^{r+1}-1$ and $q_r=(3r+2)/(2r+1)$.  By Theorem~\ref{thm:fixed-threshold}, a $c_r$-gap decision query can be answered in $\Oh_{d,r}(n^{q_r})$ time.  To obtain a $(c_r+\eps)$-approximation of the discrete Fr\'echet distance, we follow the approach of Liu and Wang~\cite{LiuWang26}.

We first apply the algorithm of Bringmann and Mulzer~\cite{BringmannMulzer16} with approximation factor $\alpha=n^{2-q_r}$ to obtain a value $A$ satisfying
$d^*\le A\le\alpha d^*,$
where $d^*=\ddF(P,Q)$.  This takes $O(n\log n+n^2/\alpha)$ time, which is within our target running time.  If $A=0$, we return $0$.

Otherwise, set $\eta=\eps/c_r$ and consider the geometric sequence
\[
  g_i=(1+\eta)^i\frac{A}{\alpha(1+\eta)},\qquad i=0,\ldots,N,
\]
where $N$ is the smallest index for which $g_N\ge A$.  The sequence consists of $O_{r,\eps}(\log n)$ elements.

We perform a binary search on this sequence using the gap decision procedure, maintaining two indices $i<j$ such that
$g_i<d^*\le c_rg_j.$
Initially, $i=0$ and $j=N$.  At each iteration, a NO answer at the midpoint replaces $i$, and a YES answer replaces $j$, thereby preserving the invariant.  When $j=i+1$, we have
\[
  d^*\le c_rg_j=c_r(1+\eta)g_i<(c_r+\eps)d^*.
\]
Thus, returning $c_rg_j$ yields the desired approximation.  The binary search requires $O_{r,\eps}(\log\log n)$ gap decision queries, so the total running time remains $\Oh_{d,r,\eps}(n^{q_r})$.

\begin{theorem}[Approximation hierarchy]\label{thm:main}
For every fixed dimension $d$, every fixed integer $r\ge0$, and every $\eps>0$, there is a deterministic $(2^{r+1}-1+\eps)$-approximation algorithm for the discrete Fr\'echet distance between two $n$-vertex curves with running time
$\Oh_{d,r,\eps}\!\left(n^{(3r+2)/(2r+1)}\right).$
\end{theorem}

In particular, for $r=2$, we obtain a deterministic $(7+\eps)$-approximation in $\Oh_{d,\eps}(n^{8/5})$ time.

\section*{AI Statement}

The authors used generative AI to assist in examining and verifying mathematical arguments. All AI-assisted contributions were critically reviewed by the authors, who take full responsibility for the correctness and content of the paper.

\end{document}